\documentclass[10pt,a4paper,twocolumn]{article}

\usepackage[margin=1.5cm]{geometry}
\usepackage[T1]{fontenc}
\usepackage[utf8]{inputenc}
\usepackage{lmodern}
\usepackage{amsmath,amssymb}
\usepackage{graphicx}
\usepackage{tikz}
\usepackage[numbers,sort&compress]{natbib}
\usepackage[hidelinks]{hyperref}
\usepackage{microtype}

\title{Shear Flows Induce a Motility Transition of \textit{Chlamydomonas} at Surfaces}

\author{
Marc Lagoin\textsuperscript{1,2},
Florian B\"{o}hme\textsuperscript{1},
Oliver B\"{a}umchen\textsuperscript{2}\\[0.5em]
\small University of Bayreuth, Experimental Physics V,
95447 Bayreuth, Germany
}

\date{This manuscript was compiled on \today}

\begin{document}
\maketitle

\begin{center}
\small
\textsuperscript{1}M.L.\ contributed equally to this work with F.B.
\par
\textsuperscript{2}To whom correspondence should be addressed.
E-mail: oliver.baeumchen@uni-bayreuth.de,
marc.lagoin@uni-bayreuth.de
\end{center}

\begin{abstract}
Surface-associated motility enables many microorganisms to explore and colonize solid interfaces, but the effects of shear flow on this mode of locomotion remain poorly understood despite the prevalence of fluid flows in natural environments.
Here, we investigate the surface motility of the photosynthetic microbe \textit{Chlamydomonas reinhardtii} under controlled laminar shear by tracking individual cells in a microfluidic channel.
In the presence of flow, we find that surface-attached cells adopt a walking gait with persistent net upstream motion.
The mean upstream velocity exhibits a threshold-like increase before reaching a plateau, with a characteristic hydrodynamic load of approximately $20\,\mathrm{pN}$, comparable to the forces involved in cilia-mediated surface adhesion.
As the flow velocity increases, cell motion becomes predominantly transverse to the flow while maintaining a net upstream bias.
High-resolution imaging reveals that the two cilia repeatedly switch between I- and V-shaped configurations in a hybrid locomotion cycle combining swimming-like ciliary actuation with gliding-like surface traction.
In the V-shaped configuration, the ciliary traction forces can act cooperatively rather than opposing each other.
Our observations suggest that external mechanical forces can induce a change in microbial locomotion through a reorganization of the existing propulsion machinery.
\end{abstract}

\noindent\textbf{Keywords:} {Microbial Motility $|$ Gliding Motion $|$ Cilia-Surface Interactions $|$ Photosynthetic Microbes}

%\section*{Significance Statement}
%The ability to translocate in complex microhabitats is a major evolutionary trait of microbial life that enables cells to search for nutrients, mating partners and optimal environmental cues. 
%Throughout vastly different pro- and eukaryotic species two major propulsion mechanisms have emerged: swimming and gliding motility enabling motion in liquid environments and on surfaces respectively. 
%For the model organism \textit{Chlamydomonas} both motility modes are mediated by the orchestrated motion of their two cilia and the perception of light signals by means of photoreceptors.
%Here, we report on a microbial walking gait of \textit{Chlamydomonas} that is realized by alternating periods of actuation and transient surface attachment of both cilia. 
%In the presence of external fluid flows this hybrid motility mode might be beneficial for the cells to efficiently optimize their living conditions in confinement.

\section*{Introduction}
Microorganisms rarely exist exclusively in the planktonic, i.e., free-swimming state.
In most natural and engineered environments, they encounter solid interfaces to which they can transiently or permanently attach \cite{jiang2021searching,berne2018bacterial,hall2004bacterial}.
Surface colonization is the first stage of biofilm formation, a process relevant to ecological cycles, medical infections, and numerous industrial applications \cite{hall2004bacterial,o2000biofilm,flemming2016biofilms}.
Prior to stable attachment and collective organization, individual cells often explore surrounding surfaces \cite{berne2018bacterial}.
Understanding the physics of this process is therefore important for describing the early stages of surface colonization.

Surface exploration relies on active motility mechanisms that allow microorganisms to translocate while remaining attached to an interface \cite{elgeti2016microswimmers,harshey2003bacterial,wadhwa2022bacterial}.
Bacterial surface motility has been extensively studied over the past decades from both biological and physical perspectives \cite{son2015live,harshey2003bacterial,wadhwa2022bacterial}.
Gliding forces have also recently been quantified in filamentous cyanobacteria, a group of photosynthetic prokaryotes \cite{kurjahn2024quantifying}.
Less is known about surface exploration in photosynthetic microalgae, despite their ecological importance and growing biotechnological interest \cite{borowitzka2013high,wijffels2010outlook}.
It remains unclear whether the physical principles governing bacterial surface motility also apply to eukaryotic microorganisms.

\begin{figure*}[t!]
\centering
\resizebox{\textwidth}{!}{%
    \begin{tikzpicture}

\node[inner sep=0pt] (A0) at (0,0) {
    \includegraphics[width=17.8cm]{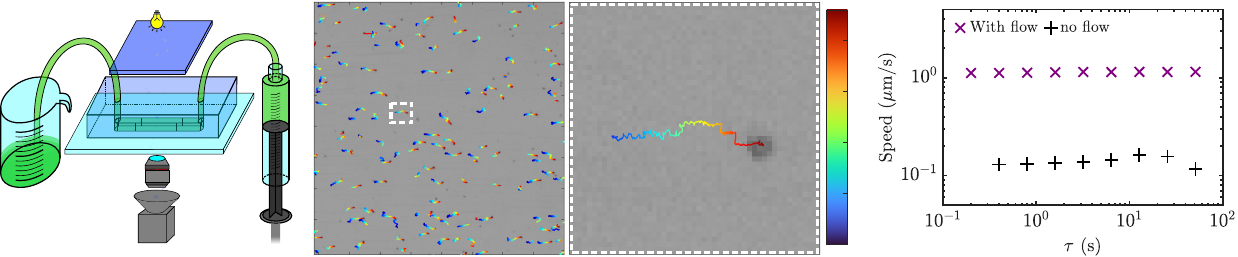}
};

\node(A1) at (-8.75,1.5) {$\mathbf{(A)}$};
\node(A1) at (-4,1.5) {$\mathbf{(B1)}$};
\node(A1) at (-0.25,1.5) {$\mathbf{(B2)}$};
\node(A1) at (4.3,1.5) {$\mathbf{(C)}$};

\node(A1) at (-7.4,1.6) {\textcolor{black}{lamp}};
\node(A1) at (-5.4,1.7) {\textcolor{black}{blue filter}};

\node(A1) at (-7.5,-0.6) {\textcolor{black}{chip}};
\node(A1) at (-5.75,-0.7) {\textcolor{black}{syringe}};
\node(A1) at (-5.75,-1.1) {\textcolor{black}{pump}};
\node(A1) at (-7.65,-1.5) {\textcolor{black}{camera}};

\node(A1) at (-3.8,-1.50) {\textcolor{black}{$x$}};
\draw[->,thick,black] (-4.25,-1.35) -- ++(0.33cm,0);
\node(A1) at (-4.05,-1.1) {\textcolor{black}{$y$}};
\draw[->,thick,black] (-4.25,-1.35) -- ++(0,0.33cm);
\node(A1) at (-1.5,0.1) {\textcolor{black}{$\tilde{u}$}};
\draw[->,thick,black] (-1,-0.1) -- ++(-1cm,0cm);
\node(A1) at (-2.0,1.5) {\textcolor{white}{$500\,\mu\mathrm{m}$}};
\draw[-,thick,white] (-2.25,1.7) -- ++(-1.1cm,0cm);
\draw[-,thick,white] (-2.25,1.7) -- ++(+1.1cm,0cm);

\draw[-,thick,white] (1.75,1.7) -- ++(-1.0cm,0cm);
\draw[-,thick,white] (1.75,1.7) -- ++(+1.0cm,0cm);
\node(A1) at (1.75,1.5) {\textcolor{white}{$50\,\mu\mathrm{m}$}};

\node(A1) at (3.65,-1.65) {\textcolor{black}{$0\,\mathrm{s}$}};
\node(A1) at (3.65,+1.65) {\textcolor{black}{$40\,\mathrm{s}$}};

    \end{tikzpicture}%
}
\caption{\textbf{Surface motility of \textit{Chlamydomonas} in the presence of shear flow.}
$\mathbf{(A)}$:~Experimental setup.
$\mathbf{(B1)}$:~Microscopy image of the cell population at the glass--water interface, acquired at $4\times$ magnification. The fluid flows from right to left with a mean velocity $\overline{u}=3.7\,\mathrm{mm}/\mathrm{s}$. The tracked trajectories are superimposed and color-coded by time.
$\mathbf{(B2)}$: Representative individual trajectory. 
$\mathbf{(C)}$: Average speed of a cell in presence and absence of the flow (computed for different timescales $\tau$). The no flow condition corresponds to a gliding \textit{Chlamydomonas} cell.
}
\label{figure_1}
\end{figure*}

Among photosynthetic microorganisms, \textit{Chlamydomonas reinhardtii} represents a unicellular model organism for studying locomotion and surface interactions \cite{jeanneret2016brief}.
Its characteristic breaststroke-like swimming relies on two motile cilia whose beating dynamics, synchronization, and mechanical coupling have been extensively studied \cite{polin2009chlamydomonas,geyer2013cell,leptos2013antiphase,wan2016coordinated}.
The forces associated with ciliary beating and swimming have been measured directly \cite{backholm2019micropipette,boddeker2020dynamic}.
Geometric confinement strongly influences the navigation and spatial exploration of swimming \textit{Chlamydomonas} \cite{ostapenko2018curvature,cammann2021emergent}.

The same two cilia that propel \textit{Chlamydomonas} during swimming also enable the cells to glide along solid substrates \cite{bloodgood1981flagella,witman2009chlamydomonas}.
Gliding relies on transient ciliary adhesion and intraflagellar transport (IFT), a bidirectional molecular transport mechanism along the ciliary axoneme \cite{pigino2009electron}.
Coupled to surface adhesion, IFT motors generate traction forces that displace the cell body \cite{shih2013intraflagellar,bloodgood1981flagella}.
Studies over the past decade have addressed the molecular machinery of gliding \cite{shih2013intraflagellar,fort2021ca2}, the population-level statistics of surface exploration \cite{till2022motility}, and the forces associated with ciliary attachment and dynamics \cite{kreis2018adhesion,engel2009total,fares2025inferring}.
Light also regulates \textit{Chlamydomonas} motility through channelrhodopsin-mediated phototaxis \cite{berthold2008channelrhodopsin} and controls cell adhesion to and detachment from substrates \cite{kreis2018adhesion,catalan2023light}.

In natural and engineered environments, including soils, freshwater habitats, biofilms, and photobioreactors, microbes can experience fluid flows or mixing \cite{witman2009chlamydomonas,carvalho2006microalgal}.
In addition to transporting nutrients and dissolved chemical compounds \cite{vogel1994life,guasto2012fluid}, these flows exert hydrodynamic forces on surface-attached cells that may interfere with gliding.
The effects of flow on swimming microorganisms have been extensively studied \cite{rusconi2014bacterial,persat2015mechanical,lagoin2025enhanced}, with various responses documented \cite{rusconi2015microbes}, including rheotaxis, upstream swimming, and flow-induced reorientation \cite{peng2020upstream}.
Much less is known about the response of gliding microalgae to external mechanical forces.
It remains unclear whether shear flow biases their gliding trajectories or changes the mode of locomotion itself.

Here, we investigate the surface motility of \textit{Chlamydomonas reinhardtii} under shear flow.
Using microfluidic experiments, we show that shear induces a transition from gliding to a hybrid motility mode that we coin 'walking', with predominantly transverse motion and net upstream displacement.
We analyze this transition using population-level statistics, estimates of the hydrodynamic forces, and direct observations of ciliary dynamics.
Our results suggest that external mechanical forces can induce a novel microbial locomotion gait by changing how the existing cellular motility machinery operates.

\section*{Experimental setup}
We study the \textit{Chlamydomonas reinhardtii} wild-type strain SAG~11-32b adsorbed at the glass--water interface of a rectangular polydimethylsiloxane (PDMS) microfluidic channel of width $W=1500\,\mu\mathrm{m}$ and height $H=100\,\mu\mathrm{m}$ or $20\,\mu\mathrm{m}$, plasma-bonded to a borosilicate glass slide.
The suspending fluid is Tris-Acetate-Phosphate (TAP) cultivation medium, whose hydrodynamic properties are assumed to be those of water.

The experimental setup and a representative inverted microscopy image are shown in Fig.~\ref{figure_1}.
Cell motion is recorded at the glass--water interface under blue light ($\lambda=470\pm10\,\mathrm{nm}$) using a narrow bandpass filter.
Before each experiment, cells are kept in darkness under zero-flow conditions for approximately $30\,\mathrm{min}$, allowing them to detach and swim freely in the bulk.
Blue illumination is then applied for $10\,\mathrm{min}$ to promote surface adsorption.
The flow is imposed for $5\,\mathrm{min}$ before acquisition to establish stationary flow conditions.

Cell trajectories are recorded over $300\,\mathrm{s}$ at $40\,\mathrm{Hz}$, with the $x$-axis pointing upstream and the $y$-axis perpendicular to the flow.
Further details on the experimental setup, cell preparation, imaging, and trajectory extraction are provided in the materials and methods section.

The flow rate is controlled by an automated syringe pump (Kd Scientific model 200 series).
For a microfluidic channel the Reynolds number is defined as
\begin{equation}
\mathrm{Re}=\frac{H\overline{u}}{\nu},
\end{equation}
where $\overline{u}$ is the mean flow velocity, $H$ the channel height, and $\nu=1.00\times10^{-6}\,\mathrm{m^2\,s^{-1}}$ the kinematic viscosity of the fluid.
The highest mean flow velocity investigated, $\overline{u}=2.8\times10^{-2}\,\mathrm{m\,s^{-1}}$, corresponds to $\mathrm{Re}\approx2.8$ for $H=100\,\mu\mathrm{m}$.
The flow is thus assumed to be laminar throughout the experiments.

From the three-dimensional Poiseuille flow profile \cite{white2006viscous}, we find that for $W/H\geq15$, the flow velocity is nearly independent of $y$ within the region $y\in[100,1400]\,\mu\mathrm{m}$.
We restrict our analysis to this region and approximate the local velocity profile as
\begin{equation}
u(z)=6\left(\frac{z}{H}-\frac{z^2}{H^2}\right)\overline{u}.
\end{equation}
To compare the two confinements, $H=100\,\mu\mathrm{m}$ and $H=20\,\mu\mathrm{m}$, we define an effective flow velocity $\tilde{u}$ by averaging the flow profile over the cell body height:
\begin{equation}
\tilde{u}\equiv\frac{1}{2R}\int_0^{2R}u(z)\,\mathrm{d}z,
\end{equation}
where $R\approx5\,\mu\mathrm{m}$ is the typical cell body radius.
The channel heights $H=100\,\mu\mathrm{m}$ and $H=20\,\mu\mathrm{m}$ correspond to weak and strong confinement, respectively.
\section*{Results}
As shown in Fig.~\ref{figure_1}, shear flow biases cell trajectories towards the positive $x$-axis.
To quantify this bias, we calculate the instantaneous velocity components from successive position increments over the acquisition interval $\tau_e=1/f_{ec}$, where $f_{ec}=40\,\mathrm{Hz}$ is the frame rate:
\begin{equation}
v_x(t)=\frac{x(t+\tau_e)-x(t)}{\tau_e},
\qquad
v_y(t)=\frac{y(t+\tau_e)-y(t)}{\tau_e}.
\label{increment_def}
\end{equation}

\begin{figure}[tbp]
\centering
\resizebox{1\linewidth}{!}{%
\begin{tikzpicture}
\node(A0) at (-5,0) {\includegraphics[width = 8.366cm]{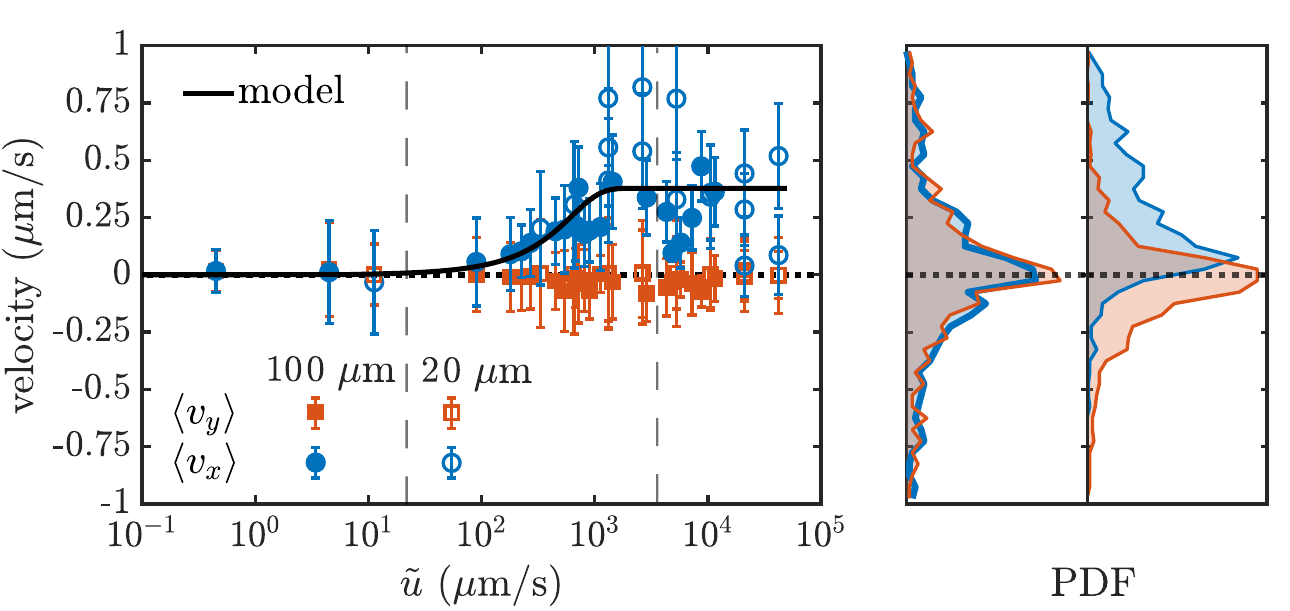}};
\node(A1) at (-9,1.75) {($\mathbf{A}$)};
\node(A1) at (-3.55,1.75) {($\mathbf{B}$)};
\node(A1) at (-7.45,1.1) {Eq.~\ref{model_prediction}};
\node(A1) at (-7.85,-0.35) {$H$};
\end{tikzpicture}%
}
\caption{\textbf{Average velocity \textit{versus} flow rate}. In blue, velocity $v_x$ ($v_x>0$ means upstream motion). In red, velocity $v_y$, perpendicular to the flow. The black line corresponds to the population model from Eq.~(\ref{model_prediction}). Dotted black line correspond to the $\langle v_y \rangle =0$ line.
$\mathbf{B}$: Probability density functions of the instantaneous velocity components $v_x$ and $v_y$, left: PDF computed for $\tilde{u}<20\,\mu\mathrm{m}/\mathrm{s}$, right: PDF computed for $\tilde{u}>5.0\times10^3\,\mu\mathrm{m}/\mathrm{s}$ for confinement $H=100\,\mu\mathrm{m}$.}\label{figure_2}
\end{figure}

Figure~\ref{figure_1}$\mathbf{C}$ compares cell speeds
measured over different time intervals $\tau$.
The cell shown under flow moves approximately ten times
faster than the cell observed without flow.
To determine how this enhanced motion contributes to
net transport, we averaged the signed velocity components
$v_x$ and $v_y$ over all times and trajectories at each
effective flow velocity $\tilde{u}$ for both channel
heights (Fig.~\ref{figure_2}$\mathbf{A}$).

\begin{figure}[tbp]
\centering
\resizebox{1\linewidth}{!}{%
\begin{tikzpicture}
\node(A0) at (-5,0) {\includegraphics[width = 8.366cm]{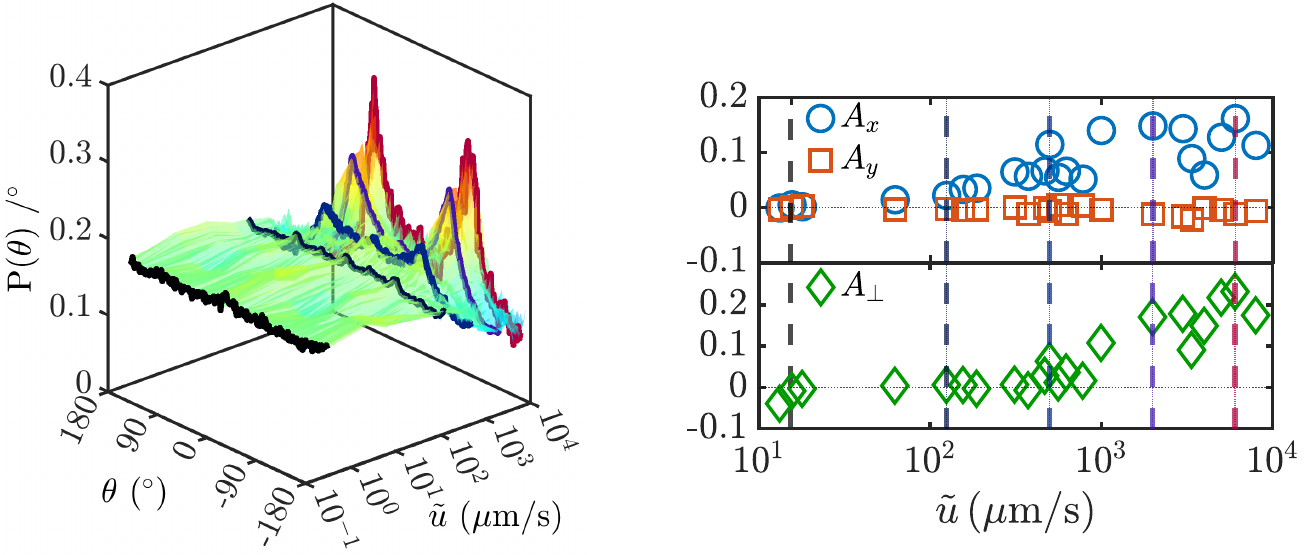}};
\node(A1) at (-9,1.75) {($\mathbf{A}$)};
\node(A2) at (-5,1.75) {($\mathbf{B}$)};

\end{tikzpicture}%
}
\caption{\textbf{ Flow-induced symmetry breaking and anisotropy of instantaneous cell motion.} ($\mathbf{A}$): Angular probability distributions of instantaneous cell velocities as a function of effective flow velocities $\tilde{u}$. Data acquired in the absence of flow are displayed at a finite abscissa 0.1 for visualization on the logarithmic scale. ($\mathbf{B}$) Longitudinal and transverse asymmetry parameters, $A_x$ and $A_y$ (top), and transverse anisotropy parameter, $A_\perp$ (bottom), as a function of $\tilde{u}$. Colored vertical dashed lines indicate the effective flow velocities corresponding few angular distributions highlighted in ($\mathbf{A}$).}\label{figure_3}
\end{figure}

At zero flow, both mean velocity components vanish, consistent with isotropic gliding in the absence of directional cues.
With increasing flow velocity, $A_x$ becomes positive,
reaching values of approximately $0.15$, while $A_y$
remains close to zero (Fig.~\ref{figure_3}$\mathbf{B}$).
Concurrently, $A_\perp$ increases to approximately $0.2$,
corresponding to a predominantly transverse orientation
of about $60\%$ of the displacements.
Preferential transverse motion thus coexists with a
statistical upstream bias, consistent with the net
transport observed in Fig.~\ref{figure_2}.

The transition, centered around $\tilde{u}\simeq10^{2}\,\mu\mathrm{m}/\mathrm{s}$, may result from the balance between the hydrodynamic load on the cell body, transmitted to the cilia, and cilia--glass adhesion forces.
The velocity probability density functions (Fig.~\ref{figure_2}$\mathbf{B}$) show that transverse to the flow distributions remain symmetric about zero, while longitudinal to the flow distributions become skewed toward positive velocities at high flow.

The gradual onset of upstream walking may result from variations in the gait threshold among cells.
In a simple population model, we characterize each cell $i$ by a gait threshold $U_i$ and an upstream velocity $V_i$, such that
\begin{equation}
v_i(\tilde{u})=V_i\Theta(\tilde{u}-U_i),
\end{equation}
where $\Theta$ is the Heaviside step function.
Assuming that $U_i$ and $V_i$ are statistically independent, the population-average upstream velocity is given by
\begin{equation}
\langle v_x\rangle(\tilde{u})=V\int_0^{\tilde{u}}p_U(s)\,\mathrm{d}s,
\end{equation}
where $V=\langle V_i\rangle$ and $p_U$ is the probability density of individual activation thresholds.
We assume a Gaussian distribution for $V_i$ and a Gaussian distribution truncated at zero for $U_i$ to ensure positive activation thresholds.
We then obtain
\begin{equation}
\langle v_x\rangle(\tilde{u})=
V\frac{
\mathrm{erf}\!\left(\frac{\tilde{u}-U}{\sqrt{2}\sigma_U}\right)
+\mathrm{erf}\!\left(\frac{U}{\sqrt{2}\sigma_U}\right)
}{
1+\mathrm{erf}\!\left(\frac{U}{\sqrt{2}\sigma_U}\right)
}.
\label{model_prediction}
\end{equation}

Here, $U$ and $\sigma_U$ are the location and scale parameters of the underlying Gaussian distribution, while $V$ is the saturation velocity.
A best fit of Eq.~(\ref{model_prediction}) to the experimental data yields $V=0.37\pm0.03\,\mu\mathrm{m}/\mathrm{s}$, $U=238\pm100\,\mu\mathrm{m}/\mathrm{s}$, and $\sigma_U=500\pm200\,\mu\mathrm{m}/\mathrm{s}$.
We use two characteristic velocities to estimate the hydrodynamic load at the transition: the most probable threshold $U$ and the mean threshold
\begin{equation}
\langle U_i\rangle =
U+\sigma_U\sqrt{\frac{2}{\pi}}
\frac{\exp\left(-\frac{U^2}{2\sigma_U^2}\right)}
{1+\mathrm{erf}\left(\frac{U}{\sqrt{2}\sigma_U}\right)}.
\end{equation}

Using the Stokes drag on the cell body as an estimate of the hydrodynamic load, we obtain
\begin{equation}
F_c=6\pi\eta R U,
\qquad
\langle F_i\rangle=6\pi\eta R\langle U_i\rangle,
\end{equation}
where $\eta$ is the fluid's dynamic viscosity and $R$ the cell body radius.
We find $\langle U_i\rangle\simeq499\,\mu\mathrm{m}/\mathrm{s}$, yielding $F_c=22\pm9\,\mathrm{pN}$ and $\langle F_i\rangle=47\pm15\,\mathrm{pN}$, with uncertainties estimated by propagation assuming no correlations between model parameters.
Both estimates give forces of the order of a few tens of piconewton.
These forces are approximately two orders of magnitude smaller than the ciliary detachment forces of $1$--$3\,\mathrm{nN}$ measured under normal loading by Kreis \textit{et al.}~\cite{kreis2018adhesion}, but comparable to the force of approximately $20\,\mathrm{pN}$ reported for gliding \textit{Chlamydomonas} by Farez \textit{et al.}~\cite{fares2025inferring}.
Our approximated force is also comparable to the oscillatory force amplitude of $26\pm5\,\mathrm{pN}$ generated by coordinated ciliary beating during swimming, measured directly by B\"{o}ddeker \textit{et al.}~\cite{boddeker2020dynamic} using micropipette force sensors.
The hydrodynamic load at the transition is thus comparable to the forces involved in both swimming and gliding.

With increasing flow velocity, the angular distributions develop two pronounced peaks at $\theta=\pm90^\circ$, revealing a strong preference for motion transverse to the flow (Fig.~\ref{figure_3}$\mathbf{A}$). This organization is quantified by the asymmetry parameters $A_x$ and $A_y$, which measure the imbalance between positive and negative velocity components along each axis, and by the anisotropy parameter $A_\perp$, which quantifies the relative prevalence of transverse and longitudinal motion (see Materials and Methods). Both $A_x$ and $A_\perp$ increase with flow velocity, whereas $A_y$ remains close to zero (Fig.~\ref{figure_3}$\mathbf{B}$), indicating that transverse motion remains symmetric while a weaker asymmetry develops along the flow axis. Although this longitudinal bias is small compared with the dominant transverse motion, it persists upon spatial and temporal averaging, resulting in the net upstream transport observed at larger scales (Figs.~\ref{figure_1} and~\ref{figure_2}).

How can a gliding cell change the direction in which
it exerts traction on the surface?
We used high-contrast imaging at $40\times$ magnification
to follow the motion of individual cilia relative to
the cell body under shear.

\begin{figure}[tbp]
\centering
\resizebox{1\linewidth}{!}{%
\begin{tikzpicture}
\node(A0) at (-5,0) {\includegraphics[width = 8.366cm]{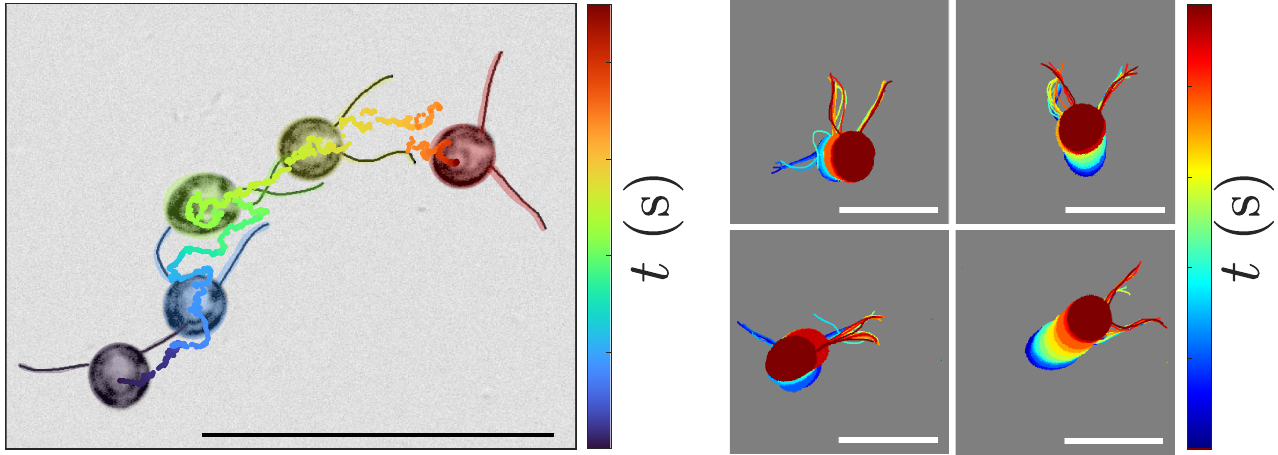}};
\node(A1) at (-8.85,1.25) {($\mathbf{A}$)};
\node(A1) at (-4.8,1.25) {($\mathbf{B}$)};

\node(A1) at (-6.5,-0.3) {$\tilde{u}$};

\node(A1) at (-5.25,1.65) {$150$};

\node(A1) at (-5.25,-1.65) {$0$};

\node(A1) at (-1.25,1.65) {$2.5$};

\node(A1) at (-1.25,-1.65) {$0$};

\node(A1) at (-4.25,1.25) {\textcolor{white}{$\mathbf{a}$}};

\node(A1) at (-2.65,1.25) {\textcolor{white}{$\mathbf{b}$}};

\node(A1) at (-4.25,-0.25) {\textcolor{white}{$\mathbf{c}$}};

\node(A1) at (-2.65,-0.25) {\textcolor{white}{$\mathbf{d}$}};

\node(A1) at (-6.6,-1.15) {$50\,\mu \mathrm{m}$};
\draw[->,thick] (-6,-0.5) -- ++(-1cm,0);

\node(A1) at (-8.55,-1.35) {\textcolor{black}{$x$}};
\draw[->,thick,black] (-9.05,-1.35) -- ++(0.33cm,0);
\node(A1) at (-8.85,-1.1) {\textcolor{black}{$y$}};
\draw[->,thick,black] (-9.05,-1.35) -- ++(0,0.33cm);

\node(A1) at (-2,-1.2) {\textcolor{white}{$20\,\mu \mathrm{m}$}};

\end{tikzpicture}%
}
\caption{\textbf{Ciliary dynamics underlying the shear-induced walking gait.}
$\mathbf{(A)}$: Representative cell trajectory recorded at $40\times$ magnification under an imposed flow of $\tilde{u}=2.0\times10^{3}\,\mu\mathrm{m}/\mathrm{s}$. Selected cilia--body configurations are highlighted along the trajectory. 
$\mathbf{(B)}$: Snapshots of the two successive phases of the locomotion cycle: ciliary detachment, reorientation, and reattachment ($\mathbf{a}$ and $\mathbf{c}$), followed by traction-driven displacement of the cell body ($\mathbf{b}$ and $\mathbf{d}$). The scale bar is $20\,\mu\mathrm{m}$.
}\label{figure_4}
\end{figure}

Under shear flow, cells repeatedly switch between two  I-configuration, the gliding configuration with both cilia antiparallel. And a V-shaped ciliary configurations where the cilia are in a cis-configuration on the same side of the cell body. Instead of maintaining the I-shaped configuration characteristic of conventional gliding (Fig.~\ref{figure_4}$\mathbf{(A)}$), the walking cycle consists of two successive phases involving ciliary actuation and surface traction.

During the first, rapid phase (Fig.~\ref{figure_4}$\mathbf{(Ba,Bc)}$), one cilium detaches from the substrate, presumably facilitated by the hydrodynamic load on the cell body.
The released cilium is repositioned through a swimming-like breaststroke motion, accompanied by cell body reorientation.
Upon reattachment, both cilia extend toward the same side of the cell, forming a V-shaped configuration.

During the second phase (Fig.~\ref{figure_4}$\mathbf{(Bb,Bd)}$), the cell body is pulled toward the attached cilia, progressively recovering the I-shaped configuration.
This displacement is consistent with conventional gliding, driven by IFT coupled to surface adhesion.
While the ciliary traction forces oppose each other in the I-shaped configuration, they can act in the same general direction in the V-shaped configuration, generating a net traction force on the cell body.

The walking cycle thus combines swimming-like ciliary
actuation with the surface traction characteristic
of gliding.
Repositioning a cilium changes the geometry of the
two surface contacts and allows the direction of
traction to change from one cycle to the next.
In the trajectory shown in
Fig.~\ref{figure_4}$\mathbf{A}$, the cell moves both
across the flow and upstream over successive cycles.

\section*{Discussion}

Under external shear flow, surface-attached
\textit{Chlamydomonas reinhardtii} cells adopt a walking
gait characterized by enhanced locomotion and the
coexistence of transverse anisotropy ($A_\perp>0$)
and longitudinal asymmetry ($A_x>0$), while transverse
symmetry is preserved ($A_y\simeq0$).
Cells can thus explore the surface preferentially
across the flow while progressively advancing against it.

At the microscopic level, walking combines two functions
of the cilia: swimming-like actuation and gliding-like
surface traction.
The repeated transition between I- and V-shaped
configurations modifies the magnitude and direction
of the resultant traction.
Cooperative ciliary traction may account for the enhanced
locomotion, while successive ciliary reorientations allow
cells to change their direction of motion.
The saturation of the mean upstream velocity suggests
that these dynamics may limit upstream progression
once walking is established.

The characteristic hydrodynamic load at the transition
is comparable to the forces involved in ciliary adhesion
during gliding~\cite{fares2025inferring} and ciliary
beating during swimming~\cite{boddeker2020dynamic}.
Hydrodynamic loading may therefore initiate walking
by facilitating ciliary detachment, although
mechanosensitive regulation cannot be ruled out.
Furthermore, the orientation dependence of ciliary
loading could favor certain attachment configurations,
potentially accounting for the observed directional
bias.
Resolving the effect of flow on individual stages of
the walking cycle remains an open question.

In natural microhabitats, walking may enable microorganisms
to explore surfaces while resisting downstream transport.
More generally, our findings illustrate how mechanical
interactions with the environment can expand the
repertoire of microbial locomotion modes through a
reorganization of existing propulsion machinery.

\section*{Materials and Methods}

\subsection*{Cell Cultivation}
Wild-type \textit{Chlamydomonas reinhardtii} cells
(SAG~11-32b) were obtained from the Göttingen Algae
Culture Collection and cultivated following the protocol
established in our laboratory~\cite{catalan2025preparation}.
Briefly, stock cultures were maintained on agar plates.
A mother culture was established in $50\,\mathrm{mL}$ of
commercial Tris--acetate--phosphate medium (REF) and
maintained by weekly transfer of $10\,\mu\mathrm{L}$
into $50\,\mathrm{mL}$ of fresh medium.
Experimental cultures were prepared three days before
measurements by inoculating $50\,\mathrm{mL}$ of fresh
TAP medium with $200\,\mu\mathrm{L}$ of the mother culture.
Cells were grown under controlled light--dark cycles
to promote synchronization, reaching a density of
approximately $10^6$~cells/mL.

\subsection*{Microfluidic Setup and Imaging}

Experiments were conducted in two rectangular polydimethylsiloxane (PDMS) microfluidic channels of width $W=1500\,\mu\mathrm{m}$ and height $H=100\,\mu\mathrm{m}$ or $20\,\mu\mathrm{m}$, plasma-bonded to borosilicate glass slides. The wafer used to mold the PDMS chips were elaborated via negative photolithography.
The suspending fluid was TAP cultivation medium, whose hydrodynamic properties were assumed identical to those of water.

The microfluidic chip was mounted on an inverted microscope (Olympus IX83) equipped with a $4\times$ objective (Olympus UPLFLN4X).
Blue illumination was provided at $\lambda=470\pm2\,\mathrm{nm}$ using a bandpass filter (NEWPORT 20BPF10-470, FWHM $10\pm2\,\mathrm{nm}$).
Cell motion was recorded through the channel height at the glass--water interface over a field of view of $2100\times1500\,\mu\mathrm{m}^2$.

Cells were introduced into the channel under slow, steady flow over several hours.
Before each experiment, cells were kept in darkness ($I<1.31\times10^{16}\,\mathrm{photons\,s^{-1}\,m^{-2}}$) under zero-flow conditions for approximately $30\,\mathrm{min}$ to allow active detachment and free swimming in the bulk.
Uniform blue illumination ($I=1.02\times10^{19}\,\mathrm{photons\,s^{-1}\,m^{-2}}$) was then applied for $10\,\mathrm{min}$ to promote surface attachment of the cells.
The desired flow rate was maintained for $5\,\mathrm{min}$ before acquisition to establish stationary flow.
No-flow reference measurements before and after each experimental series confirmed that repeated measurements did not alter cell motility.

Images were acquired for $300\,\mathrm{s}$ at a frame rate of $40\,\mathrm{frames\,s^{-1}}$ using a monochrome CMOS camera (TELEDYNE FLIR Grasshopper3 GS3-U3-51S5M-C, Sony IMX250 sensor, 8-bit digitization, $3.45\times3.45\,\mathrm{\mu m^2}$ pixel size, and $2448\times2048$ pixels. The camera features a global shutter and a $2/3$-inch sensor format. Images were stored in portable graymap (PGM) format.
Population statistics were obtained at $4\times$ magnification, while the high-resolution movies and data in Fig.~\ref{figure_4} were acquired using a $40\times$ objective (Olympus LUCPLFLN40XPH2) at 40 fps.

\subsection*{Cell Tracking}
Individual cell trajectories, represented by their time-dependent positions $(x(t),y(t))$, were reconstructed from consecutive bright-field image sequences using the open-source Python package \textit{trackpy}. Individual cells were identified as distinct image features and subsequently linked across successive frames based on their spatial positions and diameter, allowing their motion to be tracked over time. The resulting trajectories describe the two-dimensional motion of individual cells within the observation plane. The coordinate system was defined such that the $x$-axis points upstream, opposite to the mean flow direction, while the $y$-axis is perpendicular to the flow direction.

To ensure sufficient temporal information for the analysis and minimize the influence of short-lived tracking events, only trajectories with a duration exceeding $20\,\mathrm{s}$ within the field of view were retained. At an acquisition rate of $40\,\mathrm{frames\,s^{-1}}$, this corresponds to trajectories spanning more than $800$ consecutive frames.

\subsection*{Angular asymmetry and anisotropy parameters}

We denote by $p(\theta)$ the probability density of the
instantaneous velocity orientation, with $\theta=0$
corresponding to upstream motion.

The longitudinal asymmetry parameter $A_x$ compares the
probabilities of upstream and downstream motion:
\begin{equation}
A_x=
\frac{
\displaystyle\int_{-\pi/2}^{\pi/2}p(\theta)\,\mathrm{d}\theta
-
\displaystyle\int_{\pi/2}^{3\pi/2}p(\theta)\,\mathrm{d}\theta
}{
\displaystyle\int_{-\pi}^{\pi}p(\theta)\,\mathrm{d}\theta
}.
\end{equation}

The transverse asymmetry parameter $A_y$ compares the
probabilities of motion along the positive and negative
$y$-directions:
\begin{equation}
A_y=
\frac{
\displaystyle\int_{0}^{\pi}p(\theta)\,\mathrm{d}\theta
-
\displaystyle\int_{-\pi}^{0}p(\theta)\,\mathrm{d}\theta
}{
\displaystyle\int_{-\pi}^{\pi}p(\theta)\,\mathrm{d}\theta
}.
\end{equation}

Finally, the transverse anisotropy parameter $A_\perp$
compares the probabilities of predominantly transverse
($|v_y|>|v_x|$) and predominantly longitudinal
($|v_x|>|v_y|$) motion:
\begin{equation}
A_\perp=\frac{I_\perp-I_\parallel}{I_\perp+I_\parallel},
\end{equation}
where
\begin{equation}
I_\perp=
\int_{\pi/4}^{3\pi/4}p(\theta)\,\mathrm{d}\theta
+
\int_{-3\pi/4}^{-\pi/4}p(\theta)\,\mathrm{d}\theta,
\end{equation}
and
\begin{equation}
I_\parallel=
\int_{-\pi/4}^{\pi/4}p(\theta)\,\mathrm{d}\theta
+
\int_{3\pi/4}^{5\pi/4}p(\theta)\,\mathrm{d}\theta.
\end{equation}

Here, $p(\theta)$ is periodic with period $2\pi$.
All three parameters range from $-1$ to $1$ and vanish
for an isotropic angular distribution.
Positive values of $A_x$ indicate preferential upstream
motion, while positive values of $A_\perp$ indicate
preferentially transverse motion.

Uncertainties are estimated by bootstrap resampling of
entire cell trajectories with replacement.
The error bars in Fig.~\ref{figure_3} represent the
standard deviation of the parameters obtained from
2000 bootstrap realizations.

\section*{Acknowledgments}
We sincerely thank the Göttingen Algae Culture Collection (SAG) for providing the \textit{Chlamydomonas reinhardtii} wild-type strain SAG 11-32b. The authors acknowledge A.~Fragkopoulos for fruitful discussions and K.~Oetter for technical assistance. M.L.\ acknowledges the Alexander von Humboldt Foundation for generous financial support.

\section*{Author Contributions}
M.L.\ and O.B.\ designed the research. M.L.\ and F.B.\ performed the experiments. M.L.\ led the analysis of the data. All authors contributed to the interpretation of the data. M.L.\ wrote the first draft of the manuscript. All authors contributed to the preparation of the final manuscript. O.B.\ supervised the research.

\section*{Competing Interests}
The authors declare no competing interests.

\section*{Data Availability}
Data and software will be made publicly available on Zenodo after acceptance of the manuscript.

\bibliographystyle{unsrtnat}
\bibliography{refs}

\end{document}